\documentclass[12pt,letterpaper]{article}
\usepackage{amssymb,amsmath,amsthm,enumerate,nicefrac}
\usepackage{graphicx, color}
    \usepackage[driverfallback=hypertex,pagebackref=true,colorlinks]{hyperref}
    \hypersetup{linkcolor=[rgb]{.7,0,0}}
    \hypersetup{citecolor=[rgb]{0,.7,0}}
    \hypersetup{urlcolor=[rgb]{.7,0,.7}}
\usepackage{geometry}
\usepackage{epstopdf}
\usepackage{tikz}

\usepackage{float}
\floatstyle{ruled}
\newfloat{algorithm}{tbp}{loa}
\providecommand{\algorithmname}{Algorithm}
\floatname{algorithm}{\protect\algorithmname}

\usepackage[titletoc,title]{appendix}
\usepackage{url}

\newtheorem{theorem}{Theorem}
\newtheorem{lemma}{Lemma}[section]
\newtheorem{claim}[lemma]{Claim}

\newtheorem{definition}[lemma]{Definition}

\def\F{{\mathbb {F}}}

\def\poly{{\rm {poly}}}

\def\R{{R}}

\title{Exponential Lower Bounds for Non-Commutative Circuits}
\author{Ran Raz
\thanks{Department of Computer Science, Princeton University. Research supported by a Simons Investigator Award.
Email: \texttt{ran.raz.mail@gmail.com}}}
\date{}
\begin{document}
\maketitle

\begin{abstract}
We use techniques from OpenAI's recent breakthroughs in arithmetic circuit complexity~\cite{ep-geometry,ep-hierarchy} to prove exponential lower bounds for non-commutative arithmetic circuits, over every field, and for arithmetic circuits over free non-commutative rings.

Specifically, for every $n \geq 2$ and every even $d$, we give an explicit example for an $n$-variate degree-$d$ non-commutative polynomial~$f$, such that any non-commutative circuit for $f$ is of size $\geq n^{\Omega(d)}$.
We also prove that any non-commutative circuit for the determinant or the permanent of an $n \times n$ matrix is of size $\geq 2^{\Omega(n)}$.

Using the reduction of~\cite{Raz26},  
this implies
that over free non-commutative rings $R$, any arithmetic circuit that computes as a function the determinant or the permanent of a matrix, using the ring operations of addition and multiplication, is of size $\geq 2^{\Omega(n)}$, and any arithmetic circuit that computes the induced polynomial function $f: \R^n \rightarrow \R$,
using the ring operations of addition and multiplication, is of size $\geq n^{\Omega(d)}$.

{\bf AI Usage:} All proofs in this paper are by the author. We used ChatGPT 6.2 Astra to assist in writing the paper, for minor calculations and for proofreading.
\end{abstract}

\section{Introduction}

On November 23, 2026, and November 24, 2026, Anthropic and OpenAI presented major breakthroughs in arithmetic circuit complexity~\cite{claude-vp-vnp,ep-geometry,ep-hierarchy,ep-circuit-lb,ep-matrix-mult}. In particular, they proved explicit super-polynomial lower bounds for general arithmetic circuits and separated Valiant's complexity classes ${\mathsf{VP}}$ and ${\mathsf{VNP}}$~\cite{Val79}. Prior to these works, the only known lower bounds for the size of general arithmetic circuits for explicit $n$-variate degree-$d$ polynomials were $\Omega\left(n\log d\right)$ by Baur and Strassen~\cite{Str73,BS83}. 

In this work, we use techniques from~\cite{ep-geometry,ep-hierarchy} to establish explicit exponential lower bounds for the size of non-commutative arithmetic circuits, over every field, and for the size of arithmetic circuits over free non-commutative rings.

Our main result is an explicit example for an $n$-variate degree-$d$ non-commutative polynomial~$f$, such that any non-commutative circuit for $f$, over any field, is of size $\geq n^{\Omega(d)}$.
By directly embedding the 2-variate degree-$(2\lfloor n/2 \rfloor) $ polynomial $f$ in the determinant and the permanent polynomials\footnote{We note that every explicit polynomial can be embedded in the permanent when the characteristic is different than~2~\cite{Val79,HWY10} but the general embedding requires a matrix of size $\poly(n) \times \poly(n)$ and would have hence implied a lower bound of $2^{\Omega(n^{\epsilon})}$.}, similarly to~\cite{HWY11}, we prove that 
any non-commutative circuit for the determinant or the permanent of an $n \times n$ matrix, over any field, is of size $\geq 2^{\Omega(n)}$.

Using the reduction given in~\cite{Raz26}, these results imply exponential lower bounds for computations over free non-commutative rings. Specifically, consider the ring 
$R = \F\langle Z \rangle $, the free ring over~$\F$ with an infinite number of non-commutative variables (or with at least as many variables as the
function has inputs). Our results imply that 
every arithmetic circuit over $R$ that computes the induced polynomial function  $f$, as a function from $\R^n$ to $\R$, using the ring operations of addition and multiplication in $\R$, and arbitrary ring elements as constants, is of size 
$\geq n^{\Omega(d)}$.
Similarly, 
every arithmetic circuit over $R$ that computes the determinant or the permanent of an $n \times n$ matrix, as a function from $\R^{n\times n}$ to~$\R$, using the ring operations of addition and multiplication in $\R$, and arbitrary ring elements as constants, is of size 
$\geq 2^{\Omega(n)}$.

\subsection{Related Work}

Interest in non-commutative circuits goes back to the early seventies~\cite{Win70,HK71}. Lower bounds for the size of non-commutative circuits were first studied by Hyafil~\cite{Hya77}.
In~1991, Nisan proved a celebrated exponential lower bound of $n^{\Omega(n)}$ for the size of non-commutative formulas for explicit $n$-variate degree-$n$ polynomials~\cite{Nis91}. 
Nisan also explicitly listed  
proving a lower bound for non-commutative circuit size
as an open problem~\cite{Nis91}.
Until very recently, the best lower bounds for the size of non-commutative circuits for explicit $n$-variate degree-$n$ polynomials were $\Omega\left(n\log n\right)$~\cite{Str73,BS83,Nis91}.

Earlier this year,  Shastri and Willumsgaard~\cite{Sha26b} and concurrently~\cite{Raz26} proved lower bounds 
of $\Omega(n^{2})$ and $\Omega(n^{1.5})$, respectively, 
for the size of non-commutative circuits for explicit $n$-variate degree-$n$ polynomials.
The recent breakthroughs by Anthropic and OpenAI prove super-polynomial bounds of up to 
$n^{\Omega\left(\log n/(\log \log n)^2\right)}$
for the size of general circuits, and hence also for the size of non-commutative circuits~\cite{claude-vp-vnp,ep-hierarchy,ep-circuit-lb}.
One of the results of OpenAI proves a lower bound of 
$n^{\Omega\left((\log n)^{a}\right)}$ for an explicit $n$-variate polynomial of degree $(\log n)^c$, where $a,c$ are small constants~\cite{ep-hierarchy}.
Combined with the amplification technique of Carmosino, Impagliazzo,
Lovett, and Mihajlin~\cite{CILM18}, this result implies a lower bound
of $2^{\Omega(n^\epsilon)}$, for some constant $\epsilon>0$, for 
the size of non-commutative circuits for explicit $n$-variate degree-$n$ polynomials.

Hrubeš, Wigderson and Yehudayoff
initiated a direction for proving exponential lower bounds for the size of non-commutative circuits by connecting the problem to the so-called Sum-of-Squares problem~\cite{HWY11}.
Several works established  lower bounds for non-commutative circuits under additional restrictions~\cite{LMS16,LLS19,LMP19,LTS22,CH23,Sha26}.
Carmosino, Impagliazzo, Lovett and Mihajlin studied hardness amplification for non-commutative circuits, by reducing the number of input variables~\cite{CILM18}. 

Non-commutative circuits have been studied in many additional works. Some of the topics that were investigated are: 
The ${\mathsf{VP}}$ vs. ${\mathsf{VNP}}$ problem in the non-commutative setting~\cite{HWY10};
Non-commutative arithmetic circuits with division gates~\cite{HW15}; The relative hardness of permanent and determinant in the non-commutative setting~\cite{AS18,CHSS11,Bla15,Gen14}; The polynomial identity testing problem in the non-commutative setting~\cite{RS05,BW05,FS13,LMP19,GGOW16,BFGOWW19};
Arithmetic complexity over non-commutative
ring extensions~\cite{HY11} and over non-commutative algebras~\cite{CS07}.

For (apparently outdated but otherwise excellent) introductions to arithmetic circuit complexity and lower bounds for arithmetic circuits, see~\cite{SY10,BCS13,Sap21}.

\subsubsection*{Independent Works:}

Independently and prior to our work, Liu~\cite{Liu26} and Sra~\cite{Sra26} also used techniques from~\cite{ep-geometry,ep-hierarchy} to prove exponential lower bounds for the size of non-commutative circuits. Additionally, they used~\cite{ep-geometry} to establish 
a lower bound for the Sum-of-Squares problem of Hrubeš, Wigderson and Yehudayoff~\cite{HWY11}, which by~\cite[Corollary~2.3]{HWY11} implies a $2^{\Omega(n)}$ lower bound for the size of non-commutative circuits, providing an additional route for proving such bounds.

\subsection{Motivation}

Beyond the historical interest, the literature offers several motivations for studying non-commutative arithmetic circuits. 
First, many arithmetic computations of interest involve objects that do not commute, such as matrices, making non-commutative circuits a natural model to study.
Second,  one could hope  that understanding the power of non-commutative circuits will help us understand the power of general arithmetic circuits. This motivation is still valid as the best lower bounds for general arithmetic circuits are only super-polynomial and not exponential. 
Third, comparing the relative power of non-commutative and general arithmetic circuits in order to understand the computational advantage of commutativity in arithmetic computations is an interesting goal in its own right.

Finally, as mentioned above, lower bounds for non-commutative arithmetic circuits over fields directly imply corresponding lower bounds for arithmetic circuits over free non-commutative rings~\cite{Raz26}.
When considering arithmetic circuits over non-commutative rings, the non-commutativity of the model is not an imposed restriction, but rather an inherent property of the underlying algebraic structure, as the ring elements do not always commute.

\section{Preliminaries}

We denote by $[n]$ the set of integers $\{1,\ldots,n\}$. For integers $i \leq j$, we refer to the set of integers $\{i,  \ldots,j\}$ as an {\em interval}.
For a subset $I \subseteq [n]$, we denote by
$\overline{I} = [n] \setminus I$, the complement of $I$ in $[n]$.

\subsection{Arithmetic Circuits} \label{subsection: arithmetic circuits}

Arithmetic circuits are the standard computational model for arithmetic computations, such as computing the determinant or the permanent of a matrix
or the product of two matrices.
Given a field $\mathbb{F}$ and an $n$-variate polynomial $P(x_1,\ldots,x_n)$ over~$\mathbb{F}$, 
%with 
%variables $x_1,\ldots,x_n$, 
we ask: What is the minimal number of  $+, \times$ operations over $\mathbb{F}$,  needed to compute $P$?

An arithmetic circuit with input variables
$x_1,\ldots,x_n$, over $\mathbb{F}$,
is a directed acyclic graph as follows:
%All nodes are of in-degree 0 or 2.
Every node of in-degree~0 in the circuit
is labelled with either an input variable
or a field element or a product of an input variable and a field element. A node of in-degree~0  is called an {\em input } gate.
Every node of in-degree larger than~0 is labelled with either $+$ or~$\times$,
in the first case the node is a {\em sum } gate and in the second case a
{\em product} gate.
One node of out-degree 0 is called the {\em output} gate. 
In this paper, we consider 
(by default and unless said otherwise)
arithmetic circuits with a single output gate.
The circuit is called a {\em formula} if the underlying
graph is a (directed) tree.

Each node in the circuit (and in particular the output node)
computes a polynomial in the ring of polynomials $\mathbb{F}[x_1,\ldots,x_n]$ as follows. An input gate just computes the input variable, or field element, or product of input variable and  field element, that labels it. For every non-input gate $v$, if $v$ is a sum gate it computes the sum of the polynomials computed by its children, and if $v$ is a product gate it computes the product of the polynomials computed by its  children.
The polynomial computed by the circuit is the polynomial computed by the output gate.

In this paper, it will be convenient to define 
the {\em size} of a circuit as the number of gates (nodes) in it, excluding input gates that are labeled with the field element~0 (as such gates can always be removed).
We note that the size of a circuit is often defined as the total number of gates (nodes) in it or as the number of wires (edges) in it.
%The {\em depth} of a circuit is defined to be the length of the longest directed path from an input gate to to the
%output gate of the circuit.

We assume that the in-degree of every product gate in the circuit is~2.
%(If the in-degree of a product gate is~1, we can just shortcut and remove that gate).
We assume for simplicity and without loss of generality that only the output gate has out-degree 0 (as other gates with out-degree 0 can be removed). This also implies that there is a directed path from every other gate to the output gate.

%For a circuit $C$, we denote its size by $\mathsf{S}(C)$ and its depth by $\mathsf{D}(C)$.
%For a Boolean function $f$, we denote by $\mathsf{S}(f)$ the size of the smallest Boolean circuit for $f$, usually referred to as the circuit size of $f$, and by $\mathsf{D}(f)$ the smallest depth of a Boolean circuit for $f$, usually referred to as the circuit depth of $f$.

\subsection{Non-Commutative Circuits}

For a set of variables $X=\{x_1,\ldots,x_n\}$ and a field $\mathbb{F}$,
we denote by $\mathbb{F}\langle X \rangle = \mathbb{F}\langle x_1,\ldots,x_n \rangle $ the  ring of non-commutative polynomials over $x_1,\ldots,x_n$, with coefficients in $\mathbb{F}$.
A polynomial in $\mathbb{F}\langle X \rangle$ is a formal linear combination of words over the alphabet $\{x_1,\ldots,x_n\}$, with coefficients in 
$\mathbb{F}$.
The sum of two polynomials in $\mathbb{F}\langle X \rangle$ is their sum as linear combinations over $\mathbb{F}$, and their product is defined by defining the product of two monomials (words) as their concatenation and extending bilinearly to  all pairs of polynomials in $\mathbb{F}\langle X \rangle$.

Given input variables
$x_1,\ldots,x_n$ and a field $\mathbb{F}$,
non-commutative arithmetic circuits are defined in the same
way as standard arithmetic circuits, except that the children of each product gate are now ordered. Since we assume that the in-degree of every product gate is~2, we can think of the two children as the {\em left} child and the {\em right} child.
We think of the variables $x_1,\ldots,x_n$ as non-commuting.
Each node in the circuit (and in particular the output node)
computes a polynomial in the non-commutative ring of polynomials $\mathbb{F}\langle x_1,\ldots,x_n \rangle$ as follows. As before, an input gate just computes the input variable, or field element, or product of field element and input variable, that labels it. For every non-input gate $v$, if $v$ is a sum gate it computes the sum of the polynomials computed by its children, and if $v$ is a product gate it computes the product of the polynomial computed by its left child and the polynomial computed by its right child, in this order.
The polynomial computed by the circuit is the polynomial computed by the output gate.

\section{Structure of Non-Commutative Circuits} \label{sec:structure}

Throughout this section, let $\mathbb F$ be a field and let
$X=\{x_1,\ldots,x_n\}$ be a set of non-commuting input variables.
We consider non-commutative circuits for polynomials of degree $d$ in
$\mathbb F\langle X\rangle$. As in
Subsection~\ref{subsection: arithmetic circuits}, the size of a circuit
is the number of gates, excluding input gates labeled with the field
element~$0$. Sum gates may have any number of children, and each product
gate has a left child and a right child.

\subsection{Homogeneous Circuits}

A polynomial $P\in\mathbb F\langle X\rangle$ is \emph{homogeneous of
degree $d$} if every monomial with a nonzero coefficient in $P$ has
degree $d$. In particular, the zero polynomial is homogeneous of every
degree. A circuit is \emph{homogeneous} if every gate computes a
homogeneous polynomial. 

Hrubeš, Wigderson and Yehudayoff observed that the standard homogenization technique of commutative circuits works for non-commutative circuits as well~\cite{HWY11}.

\begin{lemma}\label{lem:nc-homogenization}
Let $P\in\mathbb F\langle X\rangle$ be homogeneous of degree $d\geq 1$.
If $P$ is computed by a non-commutative circuit of size $s$, then $P$
is computed by a homogeneous non-commutative circuit of size $O(sd^2)$.
\end{lemma}

\begin{proof}
Let $\Phi$ be a circuit of size $s$ for $P$. For every gate $v$ of
$\Phi$, let $P_v$ be the polynomial computed by $v$, and let $P_{v,k}$
be its homogeneous part of degree $k$. For each $0\leq k\leq d$, we
construct a gate $(v,k)$ that computes $P_{v,k}$.

At an input gate, a field element is kept in degree~$0$, and a variable,
possibly multiplied by a field element, is kept in degree~$1$. All
other components are given by input gates labeled~$0$. If $v$ is a sum
gate, we take $(v,k)$ to be the sum of $(u,k)$ over the children $u$
of $v$. This uses one sum gate for each $k$, regardless of the number
of children.

If $v$ is a product gate with left child $u$ and right child $w$, we use
\begin{equation}\label{eq:nc-product-components}
    P_{v,k}=\sum_{j=0}^k P_{u,j}P_{w,k-j}.
\end{equation}
Indeed, the contribution for each $j$ is obtained by taking a prefix
of length $j$ from the left factor and the remaining suffix from the
right factor. Thus the construction computes the required
components, and every gate computes a homogeneous polynomial. If $v$ is the output gate
of $\Phi$, we take $(v,d)$ as the output and discard unused gates.

Each original product gate gives at most
$\sum_{k=0}^d(k+1)$ product gates and $d+1$ sum gates. Each original
sum gate gives $d+1$ sum gates, and each counted input gate gives at most one
counted input gate. This gives size $O(sd^2)$.
\end{proof}

\subsection{Central Polynomials}

We use the notion of a central polynomial from~\cite{HWY11}.
A homogeneous polynomial $Q\in\mathbb F\langle X\rangle$ of degree
$d\geq 2$ is \emph{central} if there exist nonnegative integers
$k,r,t$ with
\[
    \frac d3\leq k<\frac{2d}3,\qquad r+k+t=d,
\]
and a representation
\[
    Q=\sum_i h_i g\bar h_i,
\]
where $g$ is homogeneous of degree $k$ and, for every $i$, $h_i$ and
$\bar h_i$ are homogeneous of degrees $r$ and $t$, respectively.
We call $g$ the \emph{body} of this representation. There is no
restriction on the number of terms in the sum.
The following lemma is similar to~\cite{HWY11}, with minor technical differences.

\begin{lemma}\label{lem:nc-central-decomposition}
Let $P\in\mathbb F\langle X\rangle$ be homogeneous of degree $d\geq 2$
and let $\Phi$ be a non-commutative circuit of size $s$ for $P$. Then
$P$ is a sum of at most $sd^2$ central polynomials. 
\end{lemma}

\begin{proof}
We follow the proof of~\cite[Proposition~3.2]{HWY11}. We first homogenize the circuit using 
Lemma~\ref{lem:nc-homogenization}, keeping track of
the components $P_{v,k}$ of the gates in the proof of that lemma. Let
\[
    K=\{k\in\mathbb Z : d/3\leq k<2d/3\}.
\]
We show, by induction on the gates $v$ of $\Phi$, that for every
$d/3\leq e\leq d$, the component $P_{v,e}$ is a sum of terms
\[
    h\,P_{u,k}\,\bar h,\qquad k\in K,
\]
where $u$ is a gate of $\Phi$, $P_{u,k}$ is nonzero, and
$h,\bar h$ are homogeneous with $\deg h+k+\deg\bar h=e$.
We omit zero terms throughout.

If $e\in K$, we just take $u=v$, $k=e$, and $h=\bar h=1$ whenever
$P_{v,e}$ is nonzero. Suppose now that $e\geq 2d/3$. At an input
gate the component is zero, since $d\geq 2$ and $e$ is an integer.
At a sum gate we add the representations for the degree-$e$
components of all its children.

Let $v$ be a product gate with left child $a$ and right child $b$.
Consider a term $P_{a,j}P_{b,e-j}$ in
Equation~\eqref{eq:nc-product-components}. If $j\geq d/3$, apply the
induction hypothesis to $P_{a,j}$. For each term $hP_{u,k}\bar h$ in
its representation we obtain
\[
    hP_{u,k}(\bar h P_{b,e-j}).
\]
If $j<d/3$, then $e-j\geq d/3$. Applying the induction hypothesis
to $P_{b,e-j}$ gives terms of the form
\[
    (P_{a,j}h)P_{u,k}\bar h.
\]
In both cases the two outside factors are homogeneous and their degrees
sum to $e-k$. This proves the claim.

At the output, take $e=d$ and group the terms first by $(u,k)$ and
then by $r=\deg h$. Within each group the body is $P_{u,k}$, the left
degree is $r$, and the right degree is $d-k-r$. Thus each group gives
one central polynomial. There are at most $s$ choices of $u$, since
an input labeled~$0$ has no nonzero component. There are at most $d$
choices of $k$, and, for each $k$, at most $d-k+1\leq d$ choices of
$r$. This gives at most $sd^2$ groups. 
\end{proof}

\subsection{Coefficient Tensors of Homogeneous Polynomials}

For a homogeneous polynomial
$P\in\mathbb F\langle X\rangle$ of degree $d$, its \emph{coefficient
tensor} is the function $f_P:[n]^d\to\mathbb F$ given by
\[
    f_P(z_1,\ldots,z_d)
    =\text{the coefficient of }x_{z_1}\ldots x_{z_d}\text{ in }P.
\]
For a polynomial of degree~$0$, that is, a scalar, its coefficient tensor is the scalar
itself. We also write $[n]^{[d]}$ for $[n]^d$. For $J\subseteq[d]$,
let $\overline J=[d]\setminus J$, and let $z|_J$ be the coordinates
of $z$ in~$J$, taken in increasing order. For tensors
$p:[n]^J\to\mathbb F$ and $q:[n]^{\overline J}\to\mathbb F$, we view
$p\otimes q$ as a tensor on the original $d$ positions, so that
\[
    (p\otimes q)(z)=p(z|_J)\,q(z|_{\overline J}).
\]

\begin{lemma}\label{lem:nc-body-coefficient-tensor}
Let $Q\in\mathbb F\langle X\rangle$ be a central polynomial of degree
$d$, and fix a representation $Q=\sum_i h_i g\bar h_i$ as in the
definition of a central polynomial. Let $k,r,t$ be the degrees of $g,h_i,\bar h_i$,
respectively. Let
\[
    J=\{r+1,\ldots,r+k\},\qquad h=\sum_i h_i\bar h_i.
\]
Then $f_Q=f_g\otimes f_h$, where $f_g$ occupies the positions $J$
and $f_h$ occupies the positions $\overline J$ in increasing order.
\end{lemma}

\begin{proof}
Write $z\in[n]^d$ as the concatenation $(a,b,c)$, with
$a\in[n]^r$, $b\in[n]^k$, and $c\in[n]^t$. Since the three factor
degrees are fixed, we have
\[
    f_Q(a,b,c)
    =\sum_i f_{h_i}(a)\,f_g(b)\,f_{\bar h_i}(c)
    =f_g(b)\,f_h(a,c).
\]
The last equality holds because the first $r$ letters in each word
of $h_i\bar h_i$ come from $h_i$ and the last $t$ from $\bar h_i$.
Since $z|_J=b$ and $z|_{\overline J}=(a,c)$, this proves the lemma.
\end{proof}

For a tensor $U:[n]^{[d]}\to\mathbb F$ and a set $J\subseteq[d]$,
let $M_J(U)$ be the matrix whose rows are indexed by $a\in[n]^J$
and whose columns are indexed by $b\in[n]^{\overline J}$. Its $(a,b)$
entry is $U(a\cup b)$, where $a\cup b$ agrees with $a$ on $J$ and
with $b$ on $\overline J$. We call an interval $J\subseteq[d]$
\emph{balanced} if $d/3\leq |J|\leq 2d/3$.

\begin{lemma}\label{lem:nc-grouped-interval-ranks}
Let $P\in\mathbb F\langle X\rangle$ be homogeneous of degree $d\geq 2$
and let $\Phi$ be a non-commutative circuit of size $s$ for $P$.
Then $f_P=T_1+\ldots+T_m$, where $m\leq d^2/3$, and there are
distinct balanced intervals $J_1,\ldots,J_m\subseteq\{2,\ldots,d\}$
such that
\[
    \sum_{i=1}^m \operatorname{rank}_{\mathbb F} M_{J_i}(T_i)
    \leq sd^2.
\]
\end{lemma}

\begin{proof}
By Lemma~\ref{lem:nc-central-decomposition}, write $P=Q_1+\ldots+Q_N$
as a sum of central polynomials, where $N\leq sd^2$. 
Then $f_P=\sum_{j=1}^N f_{Q_j}$.
By Lemma~\ref{lem:nc-body-coefficient-tensor}, each $f_{Q_j}$ is a
single tensor product $p\otimes q$ across an interval $J$ and its
complement, with $d/3\leq |J|<2d/3$. The $(a,b)$ entry of
$M_J(p\otimes q)$ is $p(a)q(b)$, so this matrix has rank at most one.

Group the products that give the same unordered partition
$\{J,\overline J\}$, and let $T_i$ be the sum in the $i$th group.
Choose $J_i$ to be the part that does not contain~$1$. If $J$ contains
$1$, it is a prefix and its complement is a suffix. Hence $J_i$ is
in all cases a balanced interval in $\{2,\ldots,d\}$. Interchanging
the two parts transposes the matrix. By subadditivity of rank,
$\operatorname{rank}_{\mathbb F}M_{J_i}(T_i)$ is at most the number
of products in its group. Summing over the groups proves the rank bound.

Finally, put $L=\lceil d/3\rceil$ and $R=\lfloor 2d/3\rfloor$.
There are $d-\ell$ intervals of length $\ell$ in $\{2,\ldots,d\}$,
and $L+R=d$. Thus
\[
    m\leq\sum_{\ell=L}^R(d-\ell)=\frac d2(R-L+1).
\]
For $d\geq 3$, this is at most $\frac d2(d/3+1)\leq d^2/3$.
For $d=2$ there is only one possible interval.
\end{proof}

\section{Euclidean Prices for Tensors}\label{sec:ep-prices}

We state the Euclidean Pricing Theorem of OpenAI \cite[Theorem~1.1]{ep-geometry},
\cite[Theorem~3.1]{ep-hierarchy}. Throughout this section,
$\mathbb F$ is a field.
All logarithms have base two.

\subsection{Tensors}

\begin{definition}[Tensor and Format]\label{def:ep-tensor}\normalfont
An \emph{order-$r$ tensor} of \emph{format} $(d_1,\ldots,d_r)$ is an array
\[
    T:[d_1]\times\cdots\times[d_r]\longrightarrow\mathbb F,
\]
where $[d]=\{1,\ldots,d\}$. Its $i$th index ranges over $[d_i]$. We may
use any set of $d_i$ labels for these values. Equivalently, denoting
$V_i=\mathbb F^{d_i}$ and denoting by $e_a$ the standard basis vector with 
$1$ in position $a$, the array $T$ represents the vector
\[
   \sum_{a_1,\ldots,a_r} T(a_1,\ldots,a_r)\,
       e_{a_1}\otimes\cdots\otimes e_{a_r}
       \ \in\ V_1\otimes\cdots\otimes V_r .
\]
We will sometimes refer to $V_1,\ldots,V_r$ as \emph{factors}.
Conversely, the entries of the array are the coefficients in this
basis. We denote by $\mathcal T_r$  the set of order-$r$ tensors over
$\mathbb F$, allowing all finite formats. An order-zero tensor is a scalar.
\end{definition}

\subsection{Spectral Points}

\begin{definition}[Restriction]\label{def:ep-operations}\normalfont
Let $T\in V_1\otimes\cdots\otimes V_r$ and
$U\in W_1\otimes\cdots\otimes W_r$ be order-$r$ tensors.
We say that $U$ is a \emph{restriction} of $T$, denoted $U\leq T$, if
there are linear maps $A_i:V_i\to W_i$ such that
$U=(A_1\otimes\cdots\otimes A_r)T$. 
\end{definition}

Let $T\in V_1\otimes\cdots\otimes V_r$ and
$U\in W_1\otimes\cdots\otimes W_r$ be order-$r$ tensors.
In the definition of Spectral Point (Definition~\ref{def:ep-spectral}), we view 
the tensor product $T\otimes U$ as an order-$r$ tensor in
$(V_1\otimes W_1)\otimes\cdots\otimes(V_r\otimes W_r)$. Its entry at
$((a_1,b_1),\ldots,(a_r,b_r))$ is $T(a_1,\ldots,a_r)U(b_1,\ldots,b_r)$.
We view the direct sum $T\oplus U$ as an order-$r$ tensor in
$(V_1\oplus W_1)\otimes\cdots\otimes(V_r\oplus W_r)$. Its entries
are those of $T$ when all indices are in the first block, those of $U$
when all are in the second block, and zero on mixed blocks. 

The
ordinary sum $T+U$ of two tensors of the same format adds
corresponding entries in that format.

\begin{definition}[Spectral Point]\label{def:ep-spectral}\normalfont
Fix $r\geq2$. A \emph{spectral point} for order-$r$ tensors is a function
$F:\mathcal T_r\to\mathbb R_{\geq0}$ such that, for all  $T,U\in\mathcal T_r$,
\begin{enumerate}
\item $F(0)=0$, where $0$ denotes the zero tensor of any format.
\item $F(1)=1$, where $1$ denotes the tensor of format $(1,\ldots,1)$ with sole entry $1$.
\item If $U\leq T$ then $F(U)\leq F(T)$.
\item $F(T\oplus U)=F(T)+F(U)$. 
\item $F(T\otimes U)=F(T)F(U)$.
\end{enumerate}
\end{definition}
The set of all spectral points is Strassen's \emph{asymptotic spectrum} for order-$r$ tensors
\cite{ep-strassen}.
For an excellent and comprehensive recent survey about Strassen's theory of asymptotic spectrum, see~\cite{WZ26}.

As an example, for matrices ($r=2$), the rank is a spectral point. The direct sum of two matrices is a
block diagonal matrix with two blocks, where each of the two matrices is a block. The tensor product is the Kronecker product of matrices.

In any
order $r\geq2$, we have $F(T)\geq1$ for every  $T\ne0$, as 
$1\leq T$ for any such $T$. 

If $T\in V_1\otimes\cdots\otimes V_r$,
an invertible change of basis in any of the factors $V_i$
preserves $F(T)$ because it gives restrictions in both directions.

\subsection{Euclidean Prices}

\begin{definition}[Placement]\label{def:ep-placement}\normalfont
Let $E=\mathbb R^D$ be a real Euclidean space of dimension $D\geq 1$. A \emph{placement}
of an order-$r$ tensor $T$ is a function $y:[r]\to E$. (Equivalently, we can think 
of the indices as labeled by points in $E$). Let
$y_i=y(i)$ and call $y_i$ the \emph{site} of index $i$. Different indices can have the same
site.
\end{definition}

\begin{definition}[Mean Width]\label{def:ep-width}\normalfont
The \emph{normalized mean width} $\delta$ assigns to each finite
nonempty set $S\subseteq E$ the nonnegative real number
\begin{equation}\label{eq:ep-width}
   \delta(S)=\sqrt{2\pi}\,  \mathbb E\left[\max_{s\in S}\langle g,s\rangle \right],
\end{equation}
where $g$ has independent standard normal coordinates in an orthonormal
basis of $E$. 
\end{definition}

A singleton
has width zero and $\delta(\{u,v\})=\|u-v\|$. To prove this, note that subtracting
$\langle g,u\rangle$ from the two entries of the maximum preserves the
expectation (by linearity of expectation) 
and changes the maximum to $\max(0,\langle g,v-u\rangle)$. The expectation
is equal to $\|v-u\|/\sqrt{2\pi}$, since the expectation of the absolute value of a standard normal variable is $\sqrt{2/\pi}$. In particular, $\delta(S)>0$ if $S$ contains
two distinct points. The mean width is the function denoted by $W$ in
\cite[Theorem~1.1]{ep-geometry} and by $\delta$ in \cite[Theorem~3.1]{ep-hierarchy}.

\begin{definition}[Compatible Euclidean Prices]\label{def:ep-compatible}\normalfont
A Euclidean price is a function of a tensor \emph{and} its placement,
\[
  H:\bigcup_{r\geq0}(\mathcal T_r\times E^r)
       \longrightarrow \{-\infty\}\cup\mathbb R_{\geq0},
  \qquad (T,y)\longmapsto H(T;y),
\]
such that, 
for every finite subset $S\subset E$ containing at least two points, there
is a spectral point $F_S$ for order-$|S|$ tensors, with factors
labeled by the points of $S$, such that whenever $y([r])\subseteq S$,
\begin{equation}\label{eq:ep-price}
     H(T;y)=\delta(S)\log_2 F_S(T).
\end{equation}
To evaluate $F_S(T)$, we read the indices at each point in $S$ as a single tuple.
For example, if $y_1=y_2$, the index at that point ranges over pairs
$(a_1,a_2)$, and a linear map there may act on the whole space
$V_1\otimes V_2$. 
At each unused point in $S$, we insert the factor $\mathbb F$ with value~$1$.
This means that we can use $F_S$ to evaluate tensors whose coordinates are placed in a subset of $S$. 

\emph{Compatibility} means that adjoining unused points gives the same
price. Explicitly, if $S\subseteq S'$, $|S|\geq2$, and $T$ is placed in $S$, then
\begin{equation}\label{eq:ep-compatible}
   \delta(S)\log_2 F_S(T)=\delta(S')\log_2 F_{S'}(T),
\end{equation}
where the right side uses a factor $\mathbb F$ with value~$1$ at every
new point. We use $\log_2 0=-\infty$,
so $H(0;y)=-\infty$. 
\end{definition}
Every nonzero tensor has finite price. A nonzero
tensor whose indices are all at one
point, or a nonzero scalar with no indices, has price zero.

\begin{theorem}[Existence of Compatible Euclidean Prices {\cite[Theorem~1.1]{ep-geometry}}]
\label{thm:ep-existence}
Let $\mathbb F$ be a field and let $E=\mathbb R^D$, where $D\geq1$. There exists a
compatible Euclidean price function $H$ in the sense of
Definition~\ref{def:ep-compatible}.
\end{theorem}

Theorem~1.1 of \cite{ep-geometry} also shows that $H$ can be chosen
so that, for every nonzero tensor~$T$, its price $H(T;y)$ depends only
on the labeled distances $\|y_i-y_j\|$, and $H(T;ty)=tH(T;y)$ for
every $t\geq0$, where $(ty)_i=ty_i$.

\begin{definition}[Shared Label]\label{def:ep-diagonal}\normalfont
For integers $r,q\geq1$, 
denote by $\Delta_r(q):[q]^r\to\mathbb F$
the order-$r$ tensor whose entry is $1$ if
all its arguments agree and $0$ otherwise, that is,
$\Delta_r(q)=\sum_{a=1}^q e_a^{\otimes r}$. For $r=2$ this is the
$q\times q$ identity matrix, and is called a \emph{wire} of dimension $q$.
\end{definition}

Theorem~3.1 of \cite{ep-hierarchy} states the existence of 
a compatible Euclidean price function~$H$ with certain properties. 
We note however that these properties are proved in \cite{ep-geometry,ep-hierarchy} for any compatible Euclidean price function.

\begin{theorem}[Euclidean Pricing {\cite[Theorem~3.1]{ep-hierarchy}}]
\label{thm:ep-pricing}
Let $\mathbb F$ be a field and let $E=\mathbb R^D$, where $D\geq1$. There exists a
compatible Euclidean price function $H$ in the sense of
Definition~\ref{def:ep-compatible}, such that
the following hold.
\begin{enumerate}
\item \textbf{Tensor Products:}
Tensor products add prices: Formally, let
$T,U$ have disjoint index sets $I,J$ and placements
$y:I\to E$, $z:J\to E$, respectively. Let $y\cup z:I\cup J\to E$
agree with $y$ on $I$ and with $z$ on $J$. Then
\[
   H(T\otimes U;y\cup z)=H(T;y)+H(U;z).
\]

\item \textbf{Local Maps:}
Applying a linear map to the entire factor at each site cannot increase the price.

\item \textbf{Shared Labels:}
Let $r,q\geq1$ and let $y:[r]\to E$ place the indices at $r$ distinct
sites. For $S=\{y_1,\ldots,y_r\}$ we have
\[
   H(\Delta_r(q);y)=\delta(S)\log_2 q.
\]
In particular, the price of a wire of dimension $q$ between sites
$u$ and $v$ is $\|u-v\|\log_2 q$.

\item \textbf{Ordinary Sums:}
Let $T_1,\ldots,T_m$ be tensors of the same format with the same
placement $y$, where $m\geq1$. For the set $S$
containing their occupied sites,
\begin{equation}\label{eq:ep-sum}
   H\Bigl(\sum_{j=1}^m T_j\,;y\Bigr)
     \leq \max_{1\leq j\leq m} H(T_j;y)+\delta(S)\log_2 m.
\end{equation}

\item \textbf{Closed Sublevels:}
For a fixed format, a fixed placement $y$, and $b\in\mathbb R$,
the set of tensors $T$ over $\mathbb F$ satisfying $H(T;y)\leq b$
is Zariski closed in the tensor space over $\mathbb F$
\cite[Corollary~2.4 of the full version]{ep-polynomials}, \cite[Lemma~2.1]{ep-geometry}.

(We include this item for completeness. It will not be used in this paper.)
\end{enumerate}
\end{theorem}

\begin{proof}[Proof of items~1--4]:

For item~1, take $S=y(I)\cup z(J)$. If $|S|\geq2$, compatibility allows
us to evaluate $T$, $U$, and $T\otimes U$ using the same spectral point
$F_S$. 
By 
the tensor-product property in Definition~\ref{def:ep-spectral},
$F_S(T\otimes U)=F_S(T)F_S(U)$, and the claimed equality follows
from Equation~\eqref{eq:ep-price}. 
If $|S|=1$,  both sides of the claimed equality are zero (if both tensors are non-zero).
If either tensor is zero, both sides are $-\infty$.

For item~2, a linear map at each site is a restriction. The claim follows by the
monotonicity of $F_S$ (Definition~\ref{def:ep-spectral}) and Equation~\eqref{eq:ep-price}.

For item~3, if $r\geq2$, then $\Delta_r(q)$ is the direct sum of $q$
copies of the tensor $1$ of format $(1,\ldots,1)$. Hence
$F_S(\Delta_r(q))=q$ by the direct-sum property in Definition~\ref{def:ep-spectral} and since $F_S(1)=1$, and the claimed equality follows by Equation~\eqref{eq:ep-price}. If $r=1$, the tensor is a nonzero
vector at one site and thus both sides of the equality are zero. The formula for a wire follows since
$\delta(\{u,v\})=\|u-v\|$.

For item~4, suppose $|S|\geq2$. The ordinary sum is a restriction of
the direct sum. Indeed, at a site whose factor is $V$, apply the linear
map $V^{\oplus m}\to V$ given by $(v_1,\ldots,v_m)\mapsto\sum_j v_j$.
Consequently, by the monotonicity property and the direct-sum property in Definition~\ref{def:ep-spectral},
\[
   F_S\Bigl(\sum_{j=1}^m T_j\Bigr)
      \leq \sum_{j=1}^m F_S(T_j)
      \leq m\cdot\max_{1\leq j\leq m}F_S(T_j).
\]
Taking logarithms and multiplying by $\delta(S)$ gives Equation~\eqref{eq:ep-sum}.
If $|S|=1$, the same
bound follows since every nonzero tensor there has price zero and the
zero tensor has price $-\infty$.
\end{proof}

\section{The Lower Bound}

\subsection{The Polynomial and its Euclidean Price}
\label{subsec:polynomial-price}

Let $\mathbb F$ be a field, let  $k\geq 1$ and $n \geq2$,  and let
$X=\{x_1,\ldots,x_n\}$ be a set of non-commuting input variables, as in Section~\ref{sec:structure}. We define the non-commutative
polynomial $f\in\mathbb F\langle X\rangle$ by
\begin{equation}\label{eq:repeated-word-polynomial}
    f=\sum_{b\in[n]^k}
       x_{b_1}\ldots x_{b_k}\,
       x_{b_1}\ldots x_{b_k} .
\end{equation}
Note that $f$ is a homogeneous polynomial of degree $2k$.
In each monomial in $f$, the variable chosen at position
$k+i$ is the variable chosen at position $i$.
The polynomial $f$ generalizes the {\em lifted identity polynomial} of~\cite{HWY11} and is identical to it when $n=2$.

Let $d=2k$, and let $T:[n]^{[d]}\to\mathbb F$ be the coefficient
tensor of $f$, as in Section~\ref{sec:structure}. For
$z=(z_1,\ldots,z_d)\in[n]^{[d]}$, we have
\[
   T(z)=
   \begin{cases}
      1, & \text{if } z_i=z_{k+i}\text{ for every }i\in[k],\\
      0, & \text{otherwise}.
   \end{cases}
\]
Indeed, the first $k$ entries of $z$ determine the only possible summand
in Equation~\eqref{eq:repeated-word-polynomial}, namely the one with
$b=(z_1,\ldots,z_k)$. For $i\in[k]$, let $W_i$ be the wire
$\Delta_2(n)$ of Definition~\ref{def:ep-diagonal} with indices $i$ and
$k+i$, each ranging over $[n]$. Its entry $W_i(z_i,z_{k+i})$ is $1$
when the two indices have the same value and $0$ otherwise. Hence
\[
   T(z)=\prod_{i=1}^k W_i(z_i,z_{k+i}),\qquad
   T=\bigotimes_{i=1}^k W_i,
\]
where the indices in the tensor product retain their labels in $[d]$.

Place the indices of $T$ at equally spaced points on the unit circle in
$\mathbb R^2$, in their original order. More precisely, let
$y:[d]\to\mathbb R^2$ be the placement given by
\[
   y_j=\left(\cos\frac{2\pi(j-1)}{d},\,\sin\frac{2\pi(j-1)}{d}\right)
   \qquad (j\in[d]).
\]

\begin{figure}[htbp]
    \centering
    \begin{tikzpicture}
        % Number the sites counterclockwise, starting at (1,0).
        \foreach \i in {1,...,8} {
            \coordinate (y\i) at ({45*(\i-1)}:2.35cm);
        }
        \draw[black!55, line width=0.6pt] (0,0) circle[radius=2.35cm];

        % Draw the wire joining each pair of antipodal sites.
        \foreach \i in {1,...,4} {
            \pgfmathtruncatemacro{\j}{\i+4}
            \draw[blue!55!black, line width=0.85pt] (y\i) -- (y\j);
            \node[blue!55!black] at ({45*(\i-1)+14}:1.55cm) {$W_{\i}$};
        }

        % Mark and label the sites.
        \foreach \i in {1,...,8} {
            \fill (y\i) circle[radius=1.6pt];
            \node at ({45*(\i-1)}:2.73cm) {$y_{\i}$};
        }
    \end{tikzpicture}
    \caption{The placement for $k=4$. Wire $W_i$ joins $y_i$ and $y_{i+4}$.}
    \label{fig:antipodal-wires}
\end{figure}

For every $i\in[k]$, we have $y_{k+i}=-y_i$, so the two ends of $W_i$
are at distance $2$. Let $H$ be as in Theorem~\ref{thm:ep-pricing}.
By items~1 and~3 of that theorem,
\begin{equation}\label{eq:antipodal-wire-price}
   H(T;y)
   =\sum_{i=1}^k H\bigl(W_i;y|_{\{i,k+i\}}\bigr)
   =\sum_{i=1}^k \|y_i-y_{k+i}\|\log_2 n
   =2k\log_2 n.
\end{equation}

Let $S=\{y_1,\ldots,y_d\}$. Its normalized mean width is
$\delta(S)=d\sin(\pi/d)$, so $2\leq\delta(S)<\pi$ and
$\delta(S)\to\pi$ as $k\to\infty$. Indeed, for $k\geq 2$ the convex hull
of $S$ is a regular $d$-gon of side length $2\sin(\pi/d)$, and its
normalized mean width is half its perimeter~\cite[p.~27]{ep-geometry}.
For $k=1$, the two sites are at distance $2$, so $\delta(S)=2$.

\subsection{Grouping the Terms by Partition}
\label{subsec:grouping-by-partition}

Recall that for a tensor $U:[n]^{[d]}\to\mathbb F$ and a set $J\subseteq[d]$,
we denote by $M_J(U)$ the matrix whose rows are indexed by $a\in[n]^J$
and whose columns are indexed by $b\in[n]^{\overline J}$. Its $(a,b)$
entry is $U(a\cup b)$, where $a\cup b$ agrees with $a$ on $J$ and
with $b$ on $\overline J$. We call an interval $J\subseteq[d]$
\emph{balanced} if $d/3\leq |J|\leq 2d/3$.

\begin{lemma}\label{lem:grouped-interval-ranks}
Let $f$ be the polynomial defined in Equation~\eqref{eq:repeated-word-polynomial},
let $d=2k$, and let $T$ be the coefficient tensor of $f$.
Suppose that $f$ is computed by a non-commutative circuit of size $s$.
Then $T=T_1+\cdots+T_m$ for tensors $T_i:[n]^{[d]}\to\mathbb F$,
where $m\leq d^2/3$, and there are distinct balanced intervals
$J_1,\ldots,J_m\subseteq\{2,\ldots,d\}$ such that
\[
    \sum_{i=1}^m \operatorname{rank}_{\mathbb F} M_{J_i}(T_i)
    \leq sd^2.
\]
In particular, $\operatorname{rank}_{\mathbb F} M_{J_i}(T_i)\leq sd^2$
for every $i\in[m]$.
\end{lemma}

\begin{proof}
Since $f$ is homogeneous of degree $d=2k\geq 2$, the result follows
by applying Lemma~\ref{lem:nc-grouped-interval-ranks} to $f$.
\end{proof}

\subsection{Bounding the Euclidean Price of a Summand}
\label{subsec:price-of-a-summand}

Fix a nonzero summand $T_i$, as in Lemma~\ref{lem:grouped-interval-ranks}. Let $J=J_i$ and $h=|J|$, and let
$R=\operatorname{rank}_{\mathbb F} M_J(T_i)$. 
Let $y$ be the placement from Section~\ref{subsec:polynomial-price}.
Let $H$ be as in Theorem~\ref{thm:ep-pricing}.

\begin{lemma}\label{lem:price-of-a-summand}
With the notation above,
\[
    H(T_i;y)\leq \frac{8d}{9}\log_2 n+\frac{2}{3}\log_2 R.
\]
Consequently, every summand satisfies
$$H(T_i;y)\leq \frac{8d}{9}\log_2 n+\frac{2}{3}\log_2(sd^2).$$
\end{lemma}

\begin{proof}
We follow the wire
construction in the proof of Lemma~3.2 of~\cite[pp.~7--8]{ep-hierarchy}.
The proof will follow by introducing a new tensor $W$, with a placement $\eta$, such that it is relatively simple to calculate $H(W;\eta)$ and to bound  $H(T_i;y)\leq H(W;\eta)$, using Theorem~\ref{thm:ep-pricing}.

For an integer $q\geq1$ and $z,z'\in\mathbb R^2$, we denote by $D_q(z,z')$  the
placed tensor (that is, a tensor together with its coordinates' placement)
consisting of the order-2 tensor  $\Delta_2(q)=\sum_{c=1}^q e_c\otimes e_c$ 
(see Definition~\ref{def:ep-diagonal}),
and the placement sending its first index to $z$ and its
second index to~$z'$.

Fix two distinct auxiliary sites $u,v$
inside the unit circle, and form the placed tensor
\[
 (W,\eta)=D_R(u,v)\otimes
           \bigotimes_{j\in J}D_n(u,y_j)\otimes
           \bigotimes_{j\in\overline J}D_n(v,y_j).
\]
That is, $W$ consists of an $n$-dimensional wire between $u$ and $y_j$ for each $j \in J$, 
an $n$-dimensional wire between $v$ and $y_j$ for each $j \in \overline J$, and an 
$R$-dimensional wire between $u$ and~$v$.
Formally, $W$ is the tensor product of all these wires.
Each wire has its own two indices, and $\eta$ is the union of their
placements as in item~1 of Theorem~\ref{thm:ep-pricing}. 

We claim that
\begin{equation}\label{eq:two-site-wire-cost}
 H(T_i;y)\leq H(W;\eta)=\Bigl(\sum_{j\in J}\|y_j-u\|
       +\sum_{j\in\overline J}\|y_j-v\|\Bigr)\log_2 n+\|u-v\|\log_2 R.
\end{equation}
The equality follows immediately from item~1 (tensor products) and item~3 (shared labels) of Theorem~\ref{thm:ep-pricing}.

The inequality will follow by item~2 (local maps) of Theorem~\ref{thm:ep-pricing}, by showing that $T_i$ can be obtained from $W$  by applying linear local maps to the factors of $W$.

\begin{claim}
$H(T_i;y)\leq H(W;\eta)$.
\end{claim}

\begin{proof}
Choose a rank factorization $M_J(T_i)=PQ$, 
where $P$ is a  matrix of size $n^{|J|} \times R$ and $Q$ is a matrix of size  $R \times n^{|\overline J|}$.
Let $P_{a,c}$ be the entries of $P$ 
and let $Q_{c,b}$ be the entries of $Q$, where $a\in[n]^J$, $b\in[n]^{\overline J}$,
and $c\in[R]$.  
Intuitively, we will be able to change $W$ to $T_i$ by linear local maps because
the $R$-dimensional wire between $u$ and~$v$ gives its two endpoints the same label \(c\), 
and since
for fixed assignments \(a\) on \(J\) and \(b\) on \(\overline J\), the local maps at \(u\) and~\(v\) contribute \(P_{a,c}\) and \(Q_{c,b}\), respectively. Summing over \(c\) gives the \((a,b)\) entry of \(PQ\).

Formally, we apply the following linear maps on the factors of $W$ at $u$ and
$v$, and we apply the identity maps at each of the original sites $y_j$:
\[
\begin{aligned}
  \text{at }u:\quad &\mathbb F^R\otimes(\mathbb F^n)^{\otimes h}
    \longrightarrow\mathbb F, & \quad e_c\otimes e_a &\longmapsto P_{a,c},\\
  \text{at }v:\quad &\mathbb F^R\otimes(\mathbb F^n)^{\otimes(d-h)}
    \longrightarrow\mathbb F, & \quad e_c\otimes e_b &\longmapsto Q_{c,b},
\end{aligned}
\]
where $e_a$ and $e_b$ are the standard basis vectors for $(\mathbb F^n)^{\otimes h}$ and
$(\mathbb F^n)^{\otimes(d-h)}$, respectively, indexed by the
strings $a\in[n]^h$, $b\in[n]^{d-h}$, and $e_c$ is the $c$th standard basis vectors for 
$\mathbb F^R$.

The tensor $W$, with its placement, can be written as 
\[
 W=\left( \sum_{c=1}^R\ (e_c)_u \otimes (e_c)_v \right) \otimes
 \left( \sum_{a\in[n]^{J}}\ (e_a)_u \otimes (e_a)_{y(J)} \right)
 \otimes
 \left( \sum_{b\in[n]^{\overline J}}\ (e_b)_v \otimes (e_b)_{y(\overline J)} \right)
\]
\[
\;=\;
\sum_{c=1}^R\ \sum_{a\in[n]^{J}}\ \sum_{b\in[n]^{\overline J}}\
 \left(  (e_c)_u \otimes (e_c)_v \right) \otimes
 \left(  (e_a)_u \otimes (e_a)_{y(J)} \right)
 \otimes
 \left(  (e_b)_v \otimes (e_b)_{y(\overline J)} \right)
\]
\[
\;=\;
\sum_{c=1}^R\ \sum_{a\in[n]^{J}}\ \sum_{b\in[n]^{\overline J}}\
 \left(  e_c \otimes e_a\right)_u  \otimes
 \left(  e_c \otimes e_b\right)_v 
 \otimes
 \left( e_a \right)_{y(J)} \otimes \left( e_b \right)_{y(\overline J)}
\]
%\[
%\;=\;
%\sum_{c=1}^R\ \sum_{z\in[n]^{[d]}}\ 
% \left(  e_c \otimes e_a\right)_u  \otimes
% \left(  e_c \otimes e_b\right)_v 
% \otimes
% \left( e_z \right)_{y([d])} 
%\]
where the sites of the indices of each tensor appear as a subscript.
Applying to $W$ the linear maps described above at $u$ and $v$, we get the tensor
\[
\sum_{c=1}^R\ \sum_{a\in[n]^{J}}\ \sum_{b\in[n]^{\overline J}}\
P_{a,c} Q_{c,b} \cdot
 1_u  \otimes
 1_v 
 \otimes
 \left( e_a \right)_{y(J)} \otimes \left( e_b \right)_{y(\overline J)}
\]
\[
\;=\; 1_u  \otimes
 1_v 
 \otimes
\sum_{a\in[n]^{J}}\ \sum_{b\in[n]^{\overline J}}\ \sum_{c=1}^R\
P_{a,c} Q_{c,b} \cdot
 \left( e_a \right)_{y(J)} \otimes \left( e_b \right)_{y(\overline J)}
\]
where $1_u$ and
$1_v$ denote the scalar \(1\) in the one-dimensional factors at \(u\) and \(v\), respectively.
Since $M_J(T_i)=PQ$, this is equal to
\[
1_u  \otimes
 1_v 
 \otimes
\sum_{a\in[n]^{J}}\ \sum_{b\in[n]^{\overline J}}\ M_J(T_i)_{a,b} \cdot
 \left( e_a \right)_{y(J)} \otimes \left( e_b \right)_{y(\overline J)}
\]
\[ \;=\;
1_u  \otimes
 1_v 
 \otimes
(T_i)_{y([d])}
\]
where
$M_J(T_i)_{a,b}$ are the entries of the matrix $M_J(T_i)$, and where the last 
equality follows since 
%\sum_{c=1}^{R}P_{a,c}Q_{c,b}=
$M_J(T_i)_{a,b}
=T_i(a\cup b)$.
By compatibility
(Definition~\ref{def:ep-compatible}), the price of the tensor 
$1_u  \otimes 1_v  \otimes (T_i)_{y([d])}$ is equal to $H(T_i;y)$.

Since, by item~2 (local maps) of
Theorem~\ref{thm:ep-pricing},  local maps cannot increase the price, 
$H(T_i;y)\leq H(W;\eta)$.
\end{proof}

Next, we will choose the two sites $u,v$. Let
$A=\sum_{j\in J}y_j$. Since $\sum_{j=1}^d y_j=0$, the centers of mass
of the two sets of sites, $y(J)$ and $y(\overline J)$, are $\mu_J=A/h$ and $\mu_{\overline J}=-A/(d-h)$, respectively.
The $h$ sites in $J$ are consecutive on the unit circle. Identifying
$\mathbb R^2$ with $\mathbb C$ and summing a geometric progression gives
\[
    \|A\|=\left|\sum_{\ell=0}^{h-1} e^{2\pi\mathrm{i}\ell/d}\right|
         =\frac{\sin(\pi h/d)}{\sin(\pi/d)}
         \geq\frac{\sqrt 3\,d}{2\pi}\geq\frac d4.
\]
Here we used $d/3\leq h\leq 2d/3$ and $\sin(\pi/d)\leq\pi/d$.
Since $h,d-h\leq 2d/3$, both centers of mass are at distance at least
$3/8$ from the origin. 

We will choose
\[
    u=\frac{A}{3\|A\|},\qquad v=-u.
\]
Each auxiliary site is one third of a unit from the origin toward its
respective center of mass, so the wire joining them has length $2/3$.
Figure~\ref{fig:two-auxiliary-sites} illustrates this choice.

\begin{figure}[htbp]
\centering
\begin{tikzpicture}[x=2.7cm,y=2.7cm,font=\small]
    \foreach \j in {1,...,8}
        \coordinate (y\j) at ({45*(\j-1)}:1);
    \coordinate (u) at ({-1/3},0);
    \coordinate (v) at ({ 1/3},0);
    \coordinate (muJ) at ({-(1+sqrt(2))/3},0);
    \coordinate (muK) at ({ (1+sqrt(2))/5},0);

    \draw[black!45,line width=.55pt] (0,0) circle[radius=1];
    \foreach \j in {4,5,6}
        \draw[blue!55!black,line width=.8pt] (u)--(y\j);
    \foreach \j in {1,2,3,7,8}
        \draw[blue!55!black,line width=.8pt] (v)--(y\j);
    \draw[red!60!black,densely dashed,line width=1.1pt] (u)--(v);
    \node[above,red!60!black,inner sep=3pt] at (0,0) {$\Delta_2(R)$};
    \draw[black!65] (0,-0.025)--(0,0.025);
    \node[below,inner sep=3pt] at (0,0) {$0$};

    \foreach \p in {muJ,muK}
        \draw[fill=white] (\p) circle[radius=1.7pt];
    \node[above,inner sep=3pt] at (muJ) {$\mu_J$};
    \node[above right,inner sep=2.5pt] at (muK) {$\mu_{\overline J}$};
    \foreach \p in {u,v}
        \node[fill=black,inner sep=1.85pt] at (\p) {};
    \node[below right,inner sep=2.5pt] at (u) {$u$};
    \node[below left,inner sep=2.5pt] at (v) {$v$};
    \foreach \j in {1,...,8} {
        \fill (y\j) circle[radius=1.55pt];
        \node at ({45*(\j-1)}:1.13) {$y_{\j}$};
    }
\end{tikzpicture}
\caption{The wire tensor for $d=8$ and $J=\{4,5,6\}$. The left square
$u$ supplies the sites of $J$ and the right square $v$ supplies those of
$\overline J$. The solid segments are $n$-dimensional wires. The dashed segment
is the rank wire of length $2/3$. The open circles mark the centers of
mass $\mu_J$ and $\mu_{\overline J}$.}
\label{fig:two-auxiliary-sites}
\end{figure}

For a unit vector $y_j$ and any $z\in\mathbb R^2$, the inequality
$\sqrt{x}\leq(1+x)/2$ for $x\geq0$, applied to $x=\|y_j-z\|^2$, gives
\[
    \|y_j-z\|\leq \tfrac{1+ \|y_j-z\|^2}{2} = 1-\langle y_j,z\rangle+\tfrac12\|z\|^2.
\]
Apply this with $z=u$ on $J$ and $z=v$ on $\overline J$. Since the two
sums of site vectors are $A$ and $-A$, the total length of the $d$
wires to the original sites is at most
\[
    d-\langle A,u\rangle-\langle -A,v\rangle+\frac{d}{18}
    =d-\frac{2}{3}\|A\|+\frac{d}{18}
    \leq\frac{8d}{9}.
\]
Substituting into Equation~\eqref{eq:two-site-wire-cost} proves the first bound.
The second follows from $R\leq sd^2$ for a nonzero summand and from
$H(0;y)=-\infty$ for a zero summand.
\end{proof}

\subsection{Circuit Lower Bound for $f$}
\label{subsec:circuit-lower-bound}

\begin{theorem}\label{thm:noncommutative-circuit-lower-bound}
Let $\mathbb F$ be a field, let $n\geq 2$, and let $d=2k$, where $k\geq 1$.
Let $f$ be the
$n$-variate degree-$d$ non-commutative
polynomial defined in Equation~\eqref{eq:repeated-word-polynomial}. Then,
every non-commutative circuit over $\mathbb F$ that computes $f$ has
size $\geq n^{\Omega(d)}$.
\end{theorem}

\begin{proof}
Let $\Phi$ be a non-commutative circuit of size $s$ that computes $f$.
By Lemma~\ref{lem:grouped-interval-ranks}, the coefficient tensor $T$
of $f$ can be written as $T=T_1+\cdots+T_m$, where $m\leq d^2/3$.
Let $y$ be the placement from Section~\ref{subsec:polynomial-price}
and let $S=\{y_1,\ldots,y_d\}$. Applying
Lemma~\ref{lem:price-of-a-summand} gives, for every $i\in[m]$,
\[
   H(T_i;y)\leq \frac{8d}{9}\log_2 n+\frac{2}{3}\log_2(sd^2).
\]
By Equation~\eqref{eq:antipodal-wire-price}, we have $H(T;y)=d\log_2 n$. On the other
hand, item~4 of Theorem~\ref{thm:ep-pricing}, applied to the sum
$T=T_1+\cdots+T_m$, gives
\[
\begin{aligned}
   d\log_2 n=H(T;y)
   &\leq \max_{i\in[m]} H(T_i;y)+\delta(S)\log_2 m\\
   &\leq \frac{8d}{9}\log_2 n+\frac{2}{3}\log_2(sd^2)+2\pi\log_2 d,
\end{aligned}
\]
where the last inequality uses $\delta(S)<\pi$ (see Section~\ref{subsec:polynomial-price}) and $m\leq d^2/3$.
Rearranging gives
\[
   s\geq \frac{n^{d/6}}{d^{2+3\pi}}.
\]
Since $n\geq 2$, this is at least $n^{d/7}$ for all sufficiently large
$d$, uniformly in $n$. 
\end{proof}

\subsection{Circuit Lower Bound for Determinant and Permanent}
\label{subsec:permanent-and-determinant}

Let $\mathbb F$ be a field and let $Z=(z_{ij})_{i,j\in[n]}$ be an
$n\times n$ matrix of distinct non-commuting variables. We use the row
order of multiplication, as in the definition of the permanent
in~\cite[Section~1.3]{HWY11}. The permanent and the determinant are
the degree-$n$ polynomials
\[
\begin{aligned}
  \operatorname{per}_n(Z)
    &=\sum_{\sigma\in S_n} z_{1,\sigma(1)}\ldots z_{n,\sigma(n)},\\
  \operatorname{det}_n(Z)
    &=\sum_{\sigma\in S_n}\operatorname{sgn}(\sigma)\,
                         z_{1,\sigma(1)}\ldots z_{n,\sigma(n)},
\end{aligned}
\]
where $S_n$ is the set of permutations of $[n]$ and
$\operatorname{sgn}(\sigma)$ is the sign of $\sigma$, viewed as an
element of $\mathbb F$.

\begin{theorem}\label{thm:permanent-determinant-lower-bound}
Over every field $\mathbb F$, every non-commutative circuit computing
$\operatorname{per}_n(Z)$ or $\det_n(Z)$ has size $\geq 2^{\Omega(n)}$.
\end{theorem}

\begin{proof}
Let $n=2k$. We obtain the two-variable degree-$2k$ polynomial $f$
from Equation~\eqref{eq:repeated-word-polynomial} by a substitution into
each of the two polynomials, using the block construction of~\cite{HWY11} (see also~\cite{Raz09}). 

For $\varepsilon\in\{1,-1\}$, define an $n\times n$ matrix
$M_\varepsilon$ as follows. For every $i\in[k]$, its submatrix on
rows $i,k+i$ and columns $i,k+i$, taken in that order, is
\[
  \begin{pmatrix}
    x_1                 & x_2\\
    \varepsilon x_2     & x_1
  \end{pmatrix}.
\]
All other entries are zero. Figure~\ref{fig:permanent-determinant-matrix}
shows the resulting matrix for $n=6$.

\begin{figure}[htbp]
  \centering
  \begin{tikzpicture}[x=1.12cm,y=.50cm,font=\small]
    % Shade the four entries of the submatrix with i=2.
    \foreach \r in {2,5}{
      \foreach \c in {2,5}{
        \fill[black!12] (\c-.47,-\r-.43) rectangle (\c+.47,-\r+.43);
      }
    }
    % Matrix brackets and the division after row and column k=3.
    \draw (.58,-.5) -- (.48,-.5) -- (.48,-6.5) -- (.58,-6.5);
    \draw (6.42,-.5) -- (6.52,-.5) -- (6.52,-6.5) -- (6.42,-6.5);
    \draw[densely dashed,black!50] (3.5,-.5) -- (3.5,-6.5);
    \draw[densely dashed,black!50] (.48,-3.5) -- (6.52,-3.5);
    % Row and column labels, and the zero entries.
    \foreach \r in {1,...,6}{
      \node[font=\footnotesize] at (.12,-\r) {$\r$};
      \node[font=\footnotesize] at (\r,-.06) {$\r$};
      \foreach \c in {1,...,6}{
        \pgfmathtruncatemacro{\offpair}{mod(abs(\r-\c),3)}
        \ifnum\offpair>0\relax
          \node at (\c,-\r) {$0$};
        \fi
      }
    }
    % The four entries from each pair of rows and columns.
    \foreach \i/\j in {1/4,2/5,3/6}{
      \node at (\i,-\i) {$x_1$};
      \node at (\j,-\i) {$x_2$};
      \node at (\i,-\j) {$\varepsilon x_2$};
      \node at (\j,-\j) {$x_1$};
    }
  \end{tikzpicture}
  \caption{The matrix $M_\varepsilon$ for $n=6$. The shaded entries
  form the submatrix on rows and columns $2,5$. Set $\varepsilon=1$
  for the permanent and $\varepsilon=-1$ for the determinant.}
  \label{fig:permanent-determinant-matrix}
\end{figure}

A permutation $\sigma\in S_n$ contributes a nonzero term precisely
when it maps each pair $\{i,k+i\}$ to itself. Thus, independently for
each $i\in[k]$, it either fixes both indices or interchanges them.
Let $b_i=1$ in the first case and $b_i=2$ in the second. This gives
a bijection between the contributing permutations and the strings
$b\in[2]^k$. Reading the variables in row order gives the word
\[
   x_{b_1}\ldots x_{b_k}\,
   x_{b_1}\ldots x_{b_k}.
\]
In $\operatorname{per}_n(M_1)$ this word has coefficient~$1$.
For $\det_n(M_{-1})$, let $t$ be the number of interchanged pairs.
The permutation is a product of $t$ disjoint transpositions, so its
sign is $(-1)^t$. Its selected entries contribute one minus sign
for each of those same $t$ pairs. Thus the coefficient is again~$1$.
It follows that
\[
   \operatorname{per}_n(M_1)=\operatorname{det}_n(M_{-1}) = f.
\]

In either case, replacing each input variable $z_{ij}$ by the
corresponding matrix entry turns a circuit for the original polynomial
into a circuit for $f$. This substitution does not increase the size,
since an input gate may be labeled by zero, a variable, or a scalar
multiple of a variable. The lower bound for even $n$ now follows from
Theorem~\ref{thm:noncommutative-circuit-lower-bound}, applied with two variables and degree $n$.

For odd $n$, set $z_{nn}=1$ and set all other entries in the last row
and the last column to zero. The surviving permutations fix $n$, so
this substitution gives the corresponding polynomial of dimension
$n-1$. The lower bound for $n-1$ therefore gives the claimed bound
for odd $n$ as well.
\end{proof}


\begin{thebibliography}{1}


\bibitem[AS18]{AS18}
Vikraman Arvind, Srikanth Srinivasan:
On the Hardness of the Noncommutative Determinant. Comput. Complex. 27(1): 1-29 (2018)

\bibitem[Bla15]{Bla15}
Markus Bläser:
Noncommutativity Makes Determinants Hard. Inf. Comput. 243: 133-144 (2015)

\bibitem[BCS13]{BCS13}
Peter Bürgisser, Michael Clausen, Mohammad A. Shokrollahi: Algebraic Complexity Theory. Vol. 315. Springer Science and Business Media, 2013.

\bibitem[BFGOWW19]{BFGOWW19}
Peter Bürgisser, Cole Franks, Ankit Garg, Rafael Mendes de Oliveira, Michael Walter, Avi Wigderson:
Towards a Theory of Non-Commutative Optimization: Geodesic 1st and 2nd Order Methods for Moment Maps and Polytopes. FOCS 2019: 845-861


\bibitem[BS83]{BS83}
Walter Baur, Volker Strassen:
The Complexity of Partial Derivatives. Theor. Comput. Sci. 22: 317-330 (1983)

\bibitem[BW05]{BW05}
Andrej Bogdanov, Hoeteck Wee:
More on Noncommutative Polynomial Identity Testing. CCC 2005: 92-99

\bibitem[Cla26]{claude-vp-vnp}
  Claude: $\mathrm{VP} \neq \mathrm{VNP}$ over Every Field.
  Anthropic preprint, November 23, 2026
  \href{https://github.com/anthropics/formal-math/blob/main/vp-vnp/paper.pdf}{Manuscript}


\bibitem[CH23]{CH23}
Prerona Chatterjee, Pavel Hrubeš:
New Lower Bounds Against Homogeneous Non-Commutative Circuits. CCC 2023: 13:1-13:10

\bibitem[CHNVZ25]{ep-polynomials}
  Matthias Christandl, Koen Hoeberechts, Harold Nieuwboer,
  P\'eter Vrana and Jeroen Zuiddam:
  Asymptotic Tensor Rank is Characterized by Polynomials. STOC 2025: 750-755

\bibitem[CHSS11]{CHSS11}
Steve Chien, Prahladh Harsha, Alistair Sinclair, Srikanth Srinivasan:
Almost Settling the Hardness of Noncommutative Determinant. STOC 2011: 499-508

\bibitem[CILM18]{CILM18}
Marco L. Carmosino, Russell Impagliazzo, Shachar Lovett, Ivan Mihajlin:
Hardness Amplification for Non-Commutative Arithmetic Circuits. CCC 2018: 12:1-12:16

\bibitem[CS07]{CS07}
Steve Chien, Alistair Sinclair:
Algebras with Polynomial Identities and Computing the Determinant. SIAM J. Comput. 37(1): 252-266 (2007)

\bibitem[FS13]{FS13}
Michael A. Forbes, Amir Shpilka:
Quasipolynomial-Time Identity Testing of Non-commutative and Read-Once Oblivious Algebraic Branching Programs. FOCS 2013: 243-252

\bibitem[Gen14]{Gen14}
Craig Gentry:
Noncommutative Determinant is Hard: A Simple Proof Using an Extension of Barrington's Theorem. CCC 2014: 181-187



\bibitem[GGOW16]{GGOW16}
Ankit Garg, Leonid Gurvits, Rafael Mendes de Oliveira, Avi Wigderson:
A Deterministic Polynomial Time Algorithm for Non-commutative Rational Identity Testing. FOCS 2016: 109-117

\bibitem[Hya77]{Hya77}
Laurent Hyafil:
The Power of Commutativity. FOCS 1977: 171-174


\bibitem[HK71]{HK71}
John Hopcroft, Leslie Kerr:
On Minimizing the Number of Multiplications Necessary for Matrix Multiplication.
SIAM J. Appl. Math. 20(1): 30-36, 1971

\bibitem[HW15]{HW15}
Pavel Hrubeš, Avi Wigderson:
Non-Commutative Arithmetic Circuits with Division. Theory Comput. 11: 357-393 (2015)


\bibitem[HWY10]{HWY10}
Pavel Hrubeš, Avi Wigderson, Amir Yehudayoff:
Relationless Completeness and Separations. CCC 2010: 280-290

\bibitem[HWY11]{HWY11}
Pavel Hrubeš, Avi Wigderson, Amir Yehudayoff:
Non-Commutative Circuits and the Sum-of-Squares Problem. 
J. Amer. Math. Soc. 24 (2011), 871-898

\bibitem[HY11]{HY11}
Pavel Hrubeš, Amir Yehudayoff:
Arithmetic Complexity in Ring Extensions. Theory Comput. 7(1): 119-129 (2011)

\bibitem[Liu26]{Liu26}
  Yilin Liu: Sharp Exponential Circuit Lower Bounds for the Noncommutative Permanent and Determinant.
  Hexagon preprint 2611.00994v2, November 26, 2026
  \href{https://hexagonmath.org/pdf/2611.00994v2}{Manuscript}

\bibitem[LLS19]{LLS19}
Guillaume Lagarde, Nutan Limaye, Srikanth Srinivasan:
Lower Bounds and PIT for Non-Commutative Arithmetic Circuits with Restricted Parse Trees. Comput. Complex. 28(3): 471-542 (2019)

\bibitem[LMP19]{LMP19}
Guillaume Lagarde, Guillaume Malod, Sylvain Perifel:
Non-Commutative Computations: Lower Bounds and Polynomial Identity Testing. Chic. J. Theor. Comput. Sci. 2019 (2019)

\bibitem[LMS16]{LMS16}
Nutan Limaye, Guillaume Malod, Srikanth Srinivasan:
Lower Bounds for Non-Commutative Skew Circuits. Theory Comput. 12(1): 1-38 (2016)

\bibitem[LTS22]{LTS22}
Nutan Limaye, Sébastien Tavenas, Srikanth Srinivasan:
Set-Multilinear and Non-Commutative Formula Lower Bounds for Iterated Matrix Multiplication. STOC 2022: 416-425

\bibitem[Nis91]{Nis91}
Noam Nisan:
Lower Bounds for Non-Commutative Computation (Extended Abstract). STOC 1991: 410-418

\bibitem[OAI26a]{ep-geometry}
  OpenAI: Euclidean Geometry in the Asymptotic Spectrum of Tensors.
  OpenAI Math Release preprint, November 24, 2026
  \href{https://github.com/openai/math/blob/main/preprints/Euclidean-geometry-in-the-asymptotic-spectrum-of-tensors-November-24-2026/paper.pdf}{Manuscript}

\bibitem[OAI26b]{ep-hierarchy}
  OpenAI: Paths, Trees and Grids Separate Valiant's Hierarchy.
  OpenAI Math Release preprint, November 24, 2026
  \href{https://github.com/openai/math/blob/main/preprints/Paths-trees-and-grids-separate-Valiants-hierarchy-November-24-2026/paper.pdf}{Manuscript}

\bibitem[OAI26c]{ep-circuit-lb}
  OpenAI: Circuit Lower Bounds for Hamiltonian Cycle and the Permanent.
  OpenAI Math Release preprint, November 24, 2026
  \href{https://github.com/openai/math/blob/main/preprints/Circuit-lower-bounds-for-Hamiltonian-cycle-and-the-permanent-November-24-2026/paper.pdf}{Manuscript}

\bibitem[OAI26d]{ep-matrix-mult}
  OpenAI: The Matrix Multiplication Exponent Is Nine Fourths.
  OpenAI Math Release preprint, November 24, 2026
  \href{https://github.com/openai/math/blob/main/preprints/The-matrix-multiplication-exponent-is-nine-fourths-November-24-2026/paper.pdf}{Manuscript}


\bibitem[Raz09]{Raz09}
Ran Raz:
Multi-Linear Formulas for Permanent and Determinant are of Super-Polynomial Size. J. ACM 56(2): 8:1-8:17 (2009)

\bibitem[Raz26]{Raz26}
Ran Raz:
A Lower Bound for Non-Commutative Circuits.
FOCS 2026

\bibitem[RS05]{RS05}
Ran Raz, Amir Shpilka:
Deterministic Polynomial Identity Testing in Non-Commutative Models. Comput. Complex. 14(1): 1-19 (2005)

\bibitem[Sap21]{Sap21}
Ramprasad Saptharishi: A Survey of Lower Bounds in Arithmetic Circuit Complexity. 
URL: https://github.com/dasarpmar/lowerbounds-survey

\bibitem[Sha26]{Sha26}
Pratik Shastri:
Lower Bounds for Noncommutative Circuits with
Low Syntactic Degree. ITCS 2026:  115:1–115:9

\bibitem[Sra26]{Sra26}
  Suvrit Sra: Euclidean Tensor Prices and Sharp Multiquadratic Composition Bounds.
  Hexagon preprint 2611.01066v1, November 25, 2026
  \href{https://hexagonmath.org/pdf/2611.01066v1}{Manuscript}


\bibitem[Str73]{Str73}
Volker Strassen: Die Berechnungskomplexitat Von Elementarsymmetrischen Funktionen Und Von Interpolationskoeffizienten. Numerische Mathematik, 20(3): 238–251, 1973

\bibitem[Str88]{ep-strassen}
  Volker Strassen: The Asymptotic Spectrum of Tensors.
  Journal f\"ur die reine und angewandte Mathematik,
  384: 102-152, 1988
  \href{https://doi.org/10.1515/crll.1988.384.102}{doi:10.1515/crll.1988.384.102}.

\bibitem[SW26]{Sha26b}
Pratik Shastri, Sophus Valentin Willumsgaard:
A Quadratic Lower Bound for Noncommutative Circuits. CoRR abs/2604.20575 (2026)

\bibitem[SY10]{SY10}
Amir Shpilka, Amir Yehudayoff:
Arithmetic Circuits: A Survey of Recent Results and Open Questions. Found. Trends Theor. Comput. Sci. 5(3-4): 207-388 (2010)

\bibitem[Val79]{Val79}
Leslie G. Valiant:
Completeness Classes in Algebra. STOC 1979: 249-261

\bibitem[Win70]{Win70}
Shmuel Winograd: On the Number of Multiplications Needed
to Compute Certain Functions. Comm. on Pure and
Appl. Math. (23): 165–179, 1970

\bibitem[WZ26]{WZ26}
Avi Wigderson, Jeroen Zuiddam:
Asymptotic Spectra: Theory, Applications, and Extensions.
Bull. Amer. Math. Soc. 63(2): 199--331 (2026)
\href{https://doi.org/10.1090/bull/1880}{doi:10.1090/bull/1880}

  
\end{thebibliography}
\end{document}